# Intracranial recordings from different subjects as a geometry prior for reading natural sounds from human fMRI

**Omer Shalev[1]*, Yuval Tamir[1]**

[1] Emphron Labs
* Corresponding author: Omer Shalev

Intracranial recordings resolve neural populations that functional MRI blurs, but they come from few patients with sparse electrode coverage. Here, we ask whether a description of natural sounds taken from electrocorticography (ECoG) in one group of people helps to read the same sounds from fMRI in another. We used public data: 15 response components from 272 electrodes in 15 patients, and the fMRI responses of 10 volunteers to the same 165 sounds. Every test was scored on sounds left out of fitting and on a held-out scan session. The two data sets arranged the sounds alike (Spearman $\rho = 0.66$). With the ECoG arrangement as the target of a regression from fMRI, unseen sounds fell into their own group in 80% of cases, against 53% for the two main directions of fMRI alone and 66% for all voxels. When ECoG and acoustic descriptions were matched for how well they identified sung music or speech by themselves, fMRI followed only the ECoG description (75% against 47% for sung music, 86% against 63% for speech). Of two unseen sounds, the right one was picked in 97.3% of pairs with ECoG and in 94.5% with acoustic features. This advantage was largest among speech and music. The findings suggest that intracranial recordings from a few patients can serve as a prior for non-invasive measurements in other people.

## Introduction

Natural sounds leave a structured response in human auditory cortex. Functional MRI (fMRI) studies have separated responses to frequency, pitch and spectrotemporal modulation in and around primary auditory cortex from responses to speech and music in neighbouring cortex[1]. Regions that respond to the human voice[2] and to categories of natural sound[3] have been mapped in the same way.

An fMRI voxel pools the activity of many neural populations. Norman-Haignere and colleagues[4] recorded from the cortical surface of 15 patients while they listened to 165 natural sounds, and split the responses of 272 electrodes into 15 components. One component responded almost only to sung music. It could not be rebuilt from the components found earlier with fMRI for the same sounds[1], and the authors reported that selectivity for song in fMRI voxels was weak compared with the electrodes. Electrocorticography (ECoG) therefore describes these sounds with detail that may lie below the resolution limit or the noise floor of fMRI. It does so in few people, and the electrodes sit where the clinical need puts them.

The two measurements are related. High-frequency power in the local field potential follows the haemodynamic signal[5], and in human auditory cortex it follows the fMRI response of other people who heard the same stimulus[6]. Representational similarity analysis compares measurements of this kind through the arrangement of the stimuli in each, without matching electrodes to voxels[7]. Encoding models go a step further. They learn a map from a description of each stimulus to the measured response and are then tested on stimuli that were not used to fit them[8–10]. For natural sounds the description has been acoustic, built from spectrotemporal modulation[11,12] or from the layers of a trained network[13].

Here we use the ECoG components as the description. Each sound is described by 15 numbers measured in the patients, and we ask whether these numbers explain the fMRI patterns of 10 other people better than acoustic features do, for sounds that were not used in fitting. We call the ECoG description a geometry prior in the following sense. A regression from the fMRI pattern of a sound is asked to follow the geometry of the sounds in ECoG, that is, how they are arranged relative to each other. The ECoG and the fMRI come from different subjects. The regression is learned on some sounds. It is then applied to the fMRI of other sounds, and we ask whether they land in the right place.

All the data are public[1,4] and we collected none. We first compared the arrangement of the 165 sounds in the two data sets. We then used the ECoG arrangement as the target of a regression from fMRI and tested whether unseen sounds fall into their groups, with acoustic features as the control. Finally we tested, in the other direction, whether fMRI patterns predicted from the ECoG description identify which of two unseen sounds was heard. Methods describes the data, the held-out scoring and the controls.

## Results

The ECoG description was taken as released by its authors[4]. They recorded 272 sound-responsive electrodes in 15 patients during 165 natural sounds of two seconds, and split the responses into 15 components without using category labels or fMRI (Fig. 1). We averaged each component over the two seconds of the sound, which gives 15 numbers for each sound. The fMRI data are the responses of 10 volunteers to the same sounds in two or three scan sessions each[1], 49,462 voxels in all. The 165 sounds belong to 12 categories. For display and for the grouping tests we merged them into five groups: sung music (11 sounds), speech (17), instrumental music (21), other voices (23) and all other sounds (93).

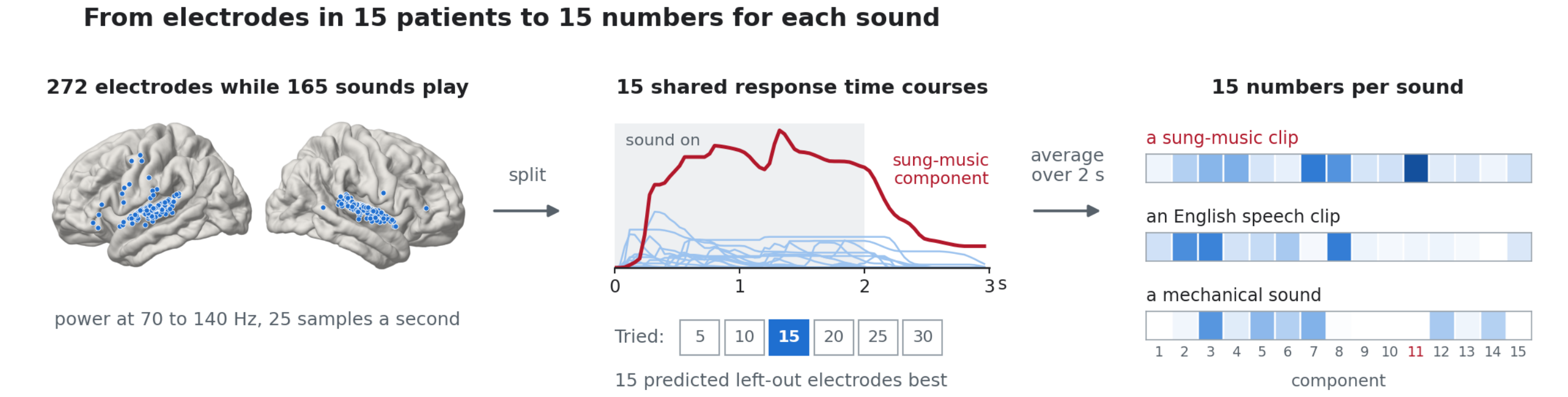

**Fig. 1 | The ECoG description of a sound.** Electrodes on the cortical surface of 15 patients (272 in all) recorded power at 70–140 Hz while 165 natural sounds were played. The original authors split these responses into 15 shared response time courses[4]; they tried 5 to 30 components and kept 15, which predicted left-out electrodes best. We average each time course over the two seconds of the sound. Right, the resulting 15 numbers for three example sounds; component 11 is the one that responds to sung music.

## ECoG and fMRI arrange the sounds alike

We first asked whether the two measurements agree on which sounds are alike. For every pair of sounds we computed how different their response patterns were, across the 272 electrodes for ECoG and across all voxels for fMRI. The two sets of 13,530 differences agreed (Spearman $\rho = 0.66$; $P = 0.0005$, permutation of the sounds; Fig. 2b). For comparison, two halves of the fMRI volunteers agreed with each other at $\rho = 0.59$.

A two-dimensional map made from each set of differences shows the same layout (Fig. 2a). Speech, sung music and instrumental music lie at the outside of both maps and the other sounds between them. After the fMRI map was turned as a whole to face the ECoG map, the positions of the sounds in the two maps correlated at $r = 0.64$. The fMRI map is the less sharp of the two: its two dimensions hold 30% of the spread of the fMRI differences, against 68% for ECoG.

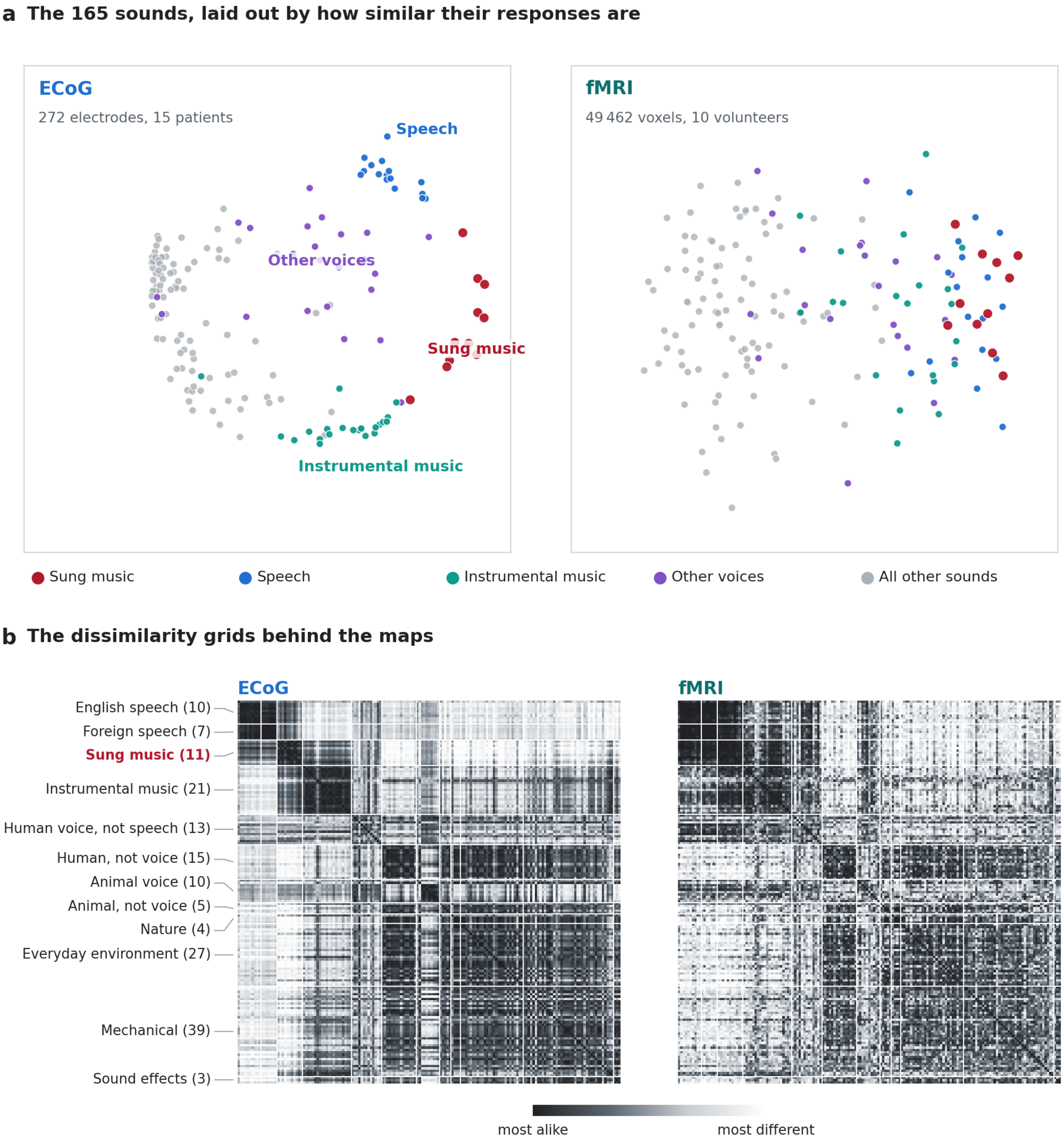

**Fig. 2 | ECoG and fMRI arrange the 165 sounds alike.** **a**, Two-dimensional maps of the sounds, made from the ECoG responses of 15 patients (left) and from the fMRI responses of 10 volunteers (right). Each dot is one sound, coloured by group. Each map is made from its own data only; the fMRI map is turned as a whole to face the same way as the ECoG map. **b**, The differences between every pair of sounds from which the maps are made, shown as ranks, with the sounds sorted by category. Spearman $\rho = 0.66$ over 13,530 pairs.

## With the ECoG arrangement as a prior, unseen sounds fall into their groups

The agreement above uses all the sounds. To test whether the ECoG arrangement helps for sounds that were not available in fitting, we learned a regression from the fMRI pattern of a sound to its position in ECoG. Let $\mathbf{x}_s$ be the fMRI pattern of sound $s$, the responses of all voxels of all volunteers, and $\mathbf{e}_s$ its position in ECoG, with one number $e_{sj}$ for each dimension $j$: two for the map of Fig. 2a, or 15 for the components. On a set $L$ of learning sounds, the regression finds for each dimension one direction $\mathbf{w}_j$ in the space of the voxels,

$$\mathbf{w}_j = \arg\min_{\mathbf{w}} \Sigma_{s \in L} (e_{sj} - \mathbf{w}^{\mathrm{T}} \mathbf{x}_s)^2 + \lambda_j \|\mathbf{w}\|^2 \tag{1}$$

where $\lambda_j$ keeps the weights small and is chosen on the learning sounds (Methods). An unseen sound $u$ is then placed from its fMRI pattern alone,

$$\hat{e}_{uj} = \mathbf{w}_j^{\mathrm{T}} \mathbf{x}_u = \Sigma_{s \in L}\, a_s(u)\, e_{sj} \tag{2}$$

The second form follows from the solution of equation (1). The weights $a_s(u)$ are computed from fMRI, and they are large for the learning sounds whose fMRI pattern resembles that of $u$ (Methods). Equation (2) shows the two ways in which ECoG helps. It decides which directions of the fMRI data are read, in place of the directions along which the fMRI data vary most. And it gives the positions among which an unseen sound is placed, as a weighted sum of the ECoG positions of the learning sounds. No ECoG response to the unseen sound enters equation (2); the components and the map themselves were made from all 165 sounds (see Limits).

We learned the regression on half of the sounds, and placed the other half from the fMRI of a scan session that was also left out. Each unseen sound was then given the group whose centre lay nearest,

$$\hat{g}(u) = \operatorname{arg\,min}_g \|\hat{\mathbf{e}}_u - \mathbf{c}_g\| \tag{3}$$

where $\mathbf{c}_g$ is the mean position of the learning sounds of group $g$. Fig. 3 shows where the sounds land with the two-dimensional map as the target.

Over 30 divisions of the sounds into halves, unseen sounds were given their own group in 79.5% of cases (95% interval 74.2 to 84.3; the five groups counted equally, chance 20%). The ECoG map by itself, without fMRI, gave 83.6%, so little was lost in passing through fMRI. Two versions of fMRI alone did worse. The two main directions of the fMRI patterns of the learning sounds, used in the same way, gave 52.8% (48.7 to 56.7). Comparing the full voxel pattern of an unseen sound with the mean pattern of each group gave 66.3% (62.5 to 69.9). The ECoG prior was ahead of the first by 26.8 points (22.3 to 31.2) and of the second by 13.2 points (9.3 to 17.1). The gain over the full voxel pattern was not even across the groups. For sung music and speech the prior was level with it (79.3% against 77.2%; difference 2.1 points, −4.5 to 8.6). For the other three groups it was ahead by 20.7 points (15.8 to 25.4).

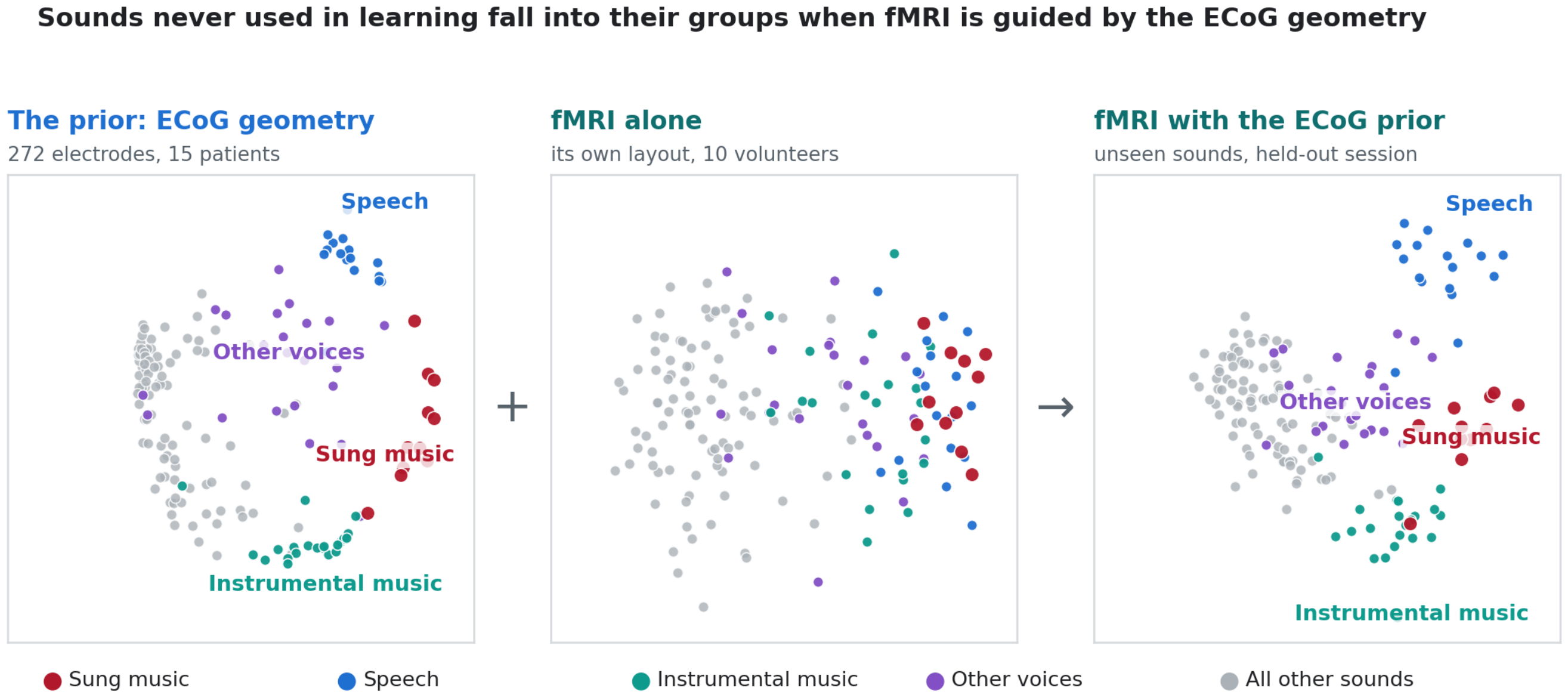

**Fig. 3 | The ECoG arrangement as a prior for fMRI.** Left, the layout of the 165 sounds in ECoG. Middle, the layout that fMRI gives by itself, from all sounds and all scan sessions. Right, each sound placed from its fMRI pattern by equation (2), with a regression that had learned on other sounds which fMRI directions follow the ECoG layout; the sound and its scan session were left out of that learning (five folds of the sounds; placement against ECoG position, $r = 0.95$ and 0.92 for the two axes).

## From an equal start, fMRI follows the ECoG description of sung music and speech

A description of the sounds can help for two reasons: it may separate the groups well by itself, and fMRI may follow it. As an acoustic control we used the 69 features released with the ECoG data, the energy in six frequency bands and in 63 bands of spectrotemporal modulation. On the learning sounds of each division, and without fMRI, we chose the 15 features that together separated the groups best. Used as the target $\mathbf{e}_s$ of equation (1), the 15 ECoG components placed unseen sounds in their own group in 79.0% of cases and the 15 acoustic features in 54.0% (difference 25.1 points, 19.8 to 29.9). The components also separated the groups better before fMRI entered (90.2% against 62.5%), so this difference mixes the two reasons.

To separate them we compared the descriptions from an equal start, for each group of sounds separately. The ECoG components do not describe all kinds of sound equally well. The original authors reported components selective for speech, for music and for sung music[4]. In the released data, four components respond most to speech and one to sung music, and each of these five separates its kind of sound from all others almost perfectly (area under the ROC curve 0.98 to 1.00). For each group we took every set of one to six ECoG components that, by itself, picked out the unseen clips of that group only as well as the 15 chosen acoustic features did, and used both as the target for fMRI (Fig. 4). For this comparison the group centres were computed by a fairer rule (Methods). For sung music, 509 sets started level with the acoustic features (64% each). Used as the target for fMRI, the ECoG sets gave 75.3% and the acoustic features 47.0%, a difference of 28.3 points (10.8 to 41.1). With the acoustic features, fMRI called 22% of the sung clips speech and 28% instrumental music. For speech, 1,326 ECoG sets started equal to the acoustic features (82% and 81%) and gave 86.3% against 63.1% from fMRI, a difference of 23.2 points (9.9 to 33.0).

The other groups did not follow this pattern. The difference was 9.3 points for instrumental music (−1.8 to 21.9) and 6.6 points for other voices (1.1 to 12.2). For the remaining sounds the acoustic features were ahead, by 5.4 points (2.6 to 8.9). The advantage at equal start is therefore clear for sung music and speech only. Four components respond most to instrumental music (area under the ROC curve 0.92 to 0.95), and for that group the advantage was not clear. Sung music rests on 11 clips and speech on 17.

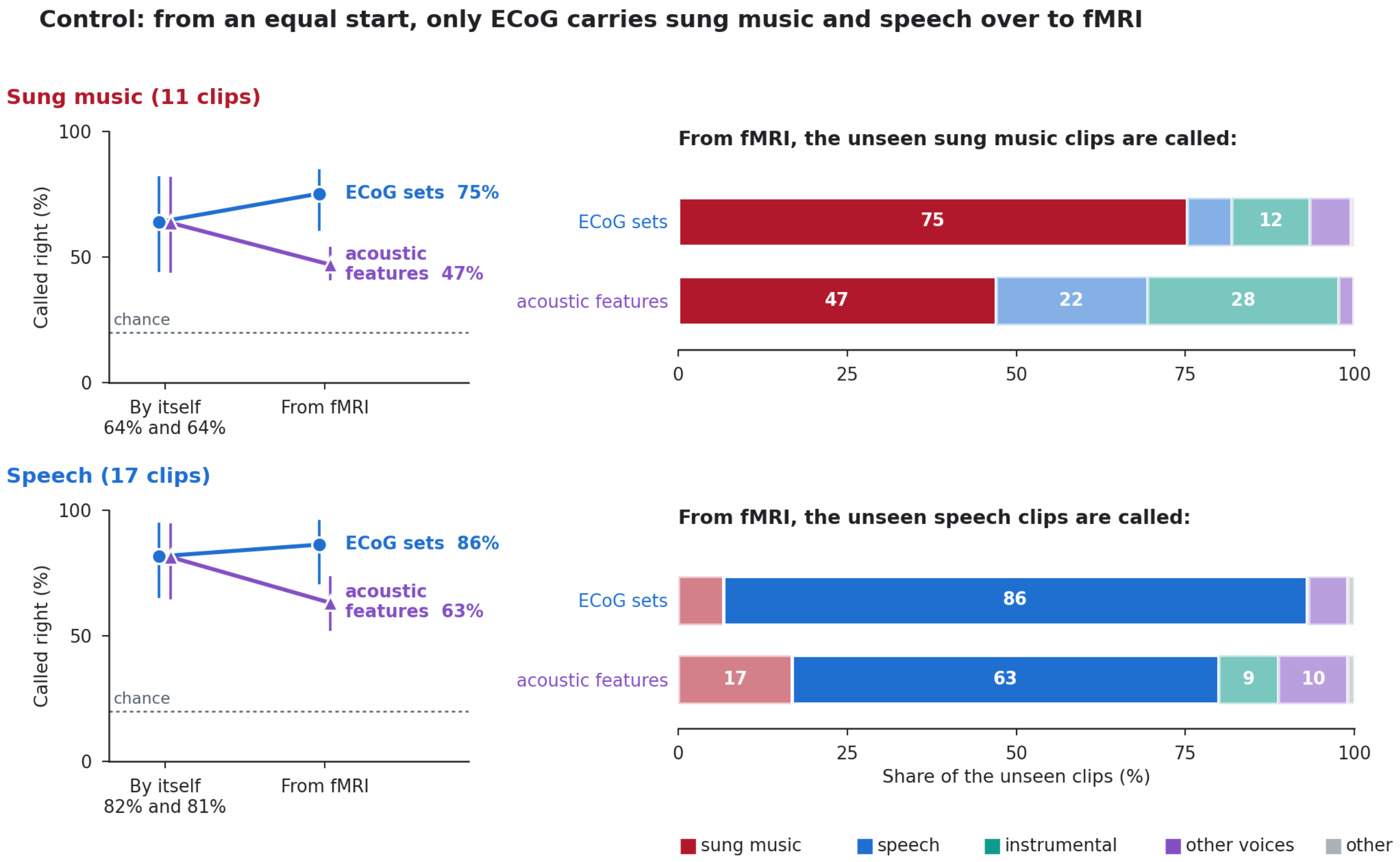

**Fig. 4 | Control at equal start for sung music and speech.** For each kind of sound, the ECoG description is the set of all groups of one to six components that pick out unseen clips of that kind by themselves as well as the 15 chosen acoustic features do (within 3 points). Left, share of the unseen clips called right, by the description itself and when placed from fMRI with it as the target; lines are 95% intervals. Right, what the unseen clips were called from fMRI. The difference from fMRI is 28 points for sung music (11 to 41) and 23 points for speech (10 to 33); the clips of that kind were resampled and the sets matched again each time. In this figure the group centres come from learning sounds that were themselves placed by a regression that left each one out (Methods).

## Of two unseen sounds, fewer are confused with ECoG

The tests so far read a description out of fMRI. We also tested the other direction, which is the usual form of an encoding model[8–10]. On half of the sounds we learned a map from the description of a sound to its fMRI pattern. For the other half we predicted the fMRI pattern from the description alone. For every pair of unseen sounds we then asked whether the two predictions matched the right patterns of a held-out scan session better than the swapped ones.

With the ECoG description the right sound was picked in 97.3% of 13,530 pairs (96.3 to 98.1), with acoustic features in 94.5% (93.0 to 95.9) and with category labels in 84.8%. ECoG was ahead of the acoustic features by 2.7 points (1.4 to 4.1), which is 370 confused pairs against 739 (Fig. 5a). When the ECoG description was attached to the wrong sounds, the score fell to chance (51.5%). ECoG also added to the other two descriptions combined: labels, acoustic features and ECoG together were ahead of labels and acoustic features by 1.9 points (1.2 to 2.6). For two sounds of the same category, where labels cannot help, ECoG gave 93.1% and acoustic features 88.1% (difference 5.0 points, 1.1 to 9.7).

The confused pairs are not spread evenly. Among speech, sung music, instrumental music and the human voice, the acoustic features confused 8% of the pairs and ECoG 2% (Fig. 5b). A sung clip and an instrumental one were confused in 19% of pairs with the acoustic features and in 1% with ECoG. In this corner ECoG was ahead by 6.0 points (2.9 to 9.6), in all other pairs by 2.2 points (0.8 to 3.7), and the corner was ahead of the rest by 3.8 points (0.5 to 7.6). This rests on sung music. Without the sung clips the corner was ahead of the rest by 1.1 points (−1.9 to 4.4). We marked the corner after seeing Fig. 5a, and it holds the kinds of sound that the category components follow. Two sung clips were told apart in 83.6% of 55 pairs with ECoG and in 63.6% with acoustic features. With 11 clips the interval of this difference of 20 points is wide (−16 to 56) and includes zero.

The same regression also names categories that were never met in learning. We learned it on the sounds of six categories and named the sounds of the other six among those six, over 200 choices of the categories. Sounds were named right in 46.6% of cases with ECoG (43.1 to 50.0) and in 38.0% with acoustic features (34.6 to 41.5), against a chance level of 16.7%. The difference was 8.6 points (5.1 to 12.3). The hardest case was sung music, which was named English speech in 51% of cases with ECoG and in 72% with acoustic features.

We asked which components these results depend on. The original authors regard 10 of the 15 components as reliable. With these 10 alone, the advantage for never-met categories was unchanged (8.7 points, 4.6 to 12.5), and the advantage for two unseen sounds was gone (0.2 points, −1.6 to 1.9). Leaving out any single component, the sung-music component included, changed either result little (two unseen sounds, 1.9 to 3.0 points; never-met categories, 7.1 to 9.2 points). The advantage for two unseen sounds therefore needs all 15 components and is not carried by any one of them.

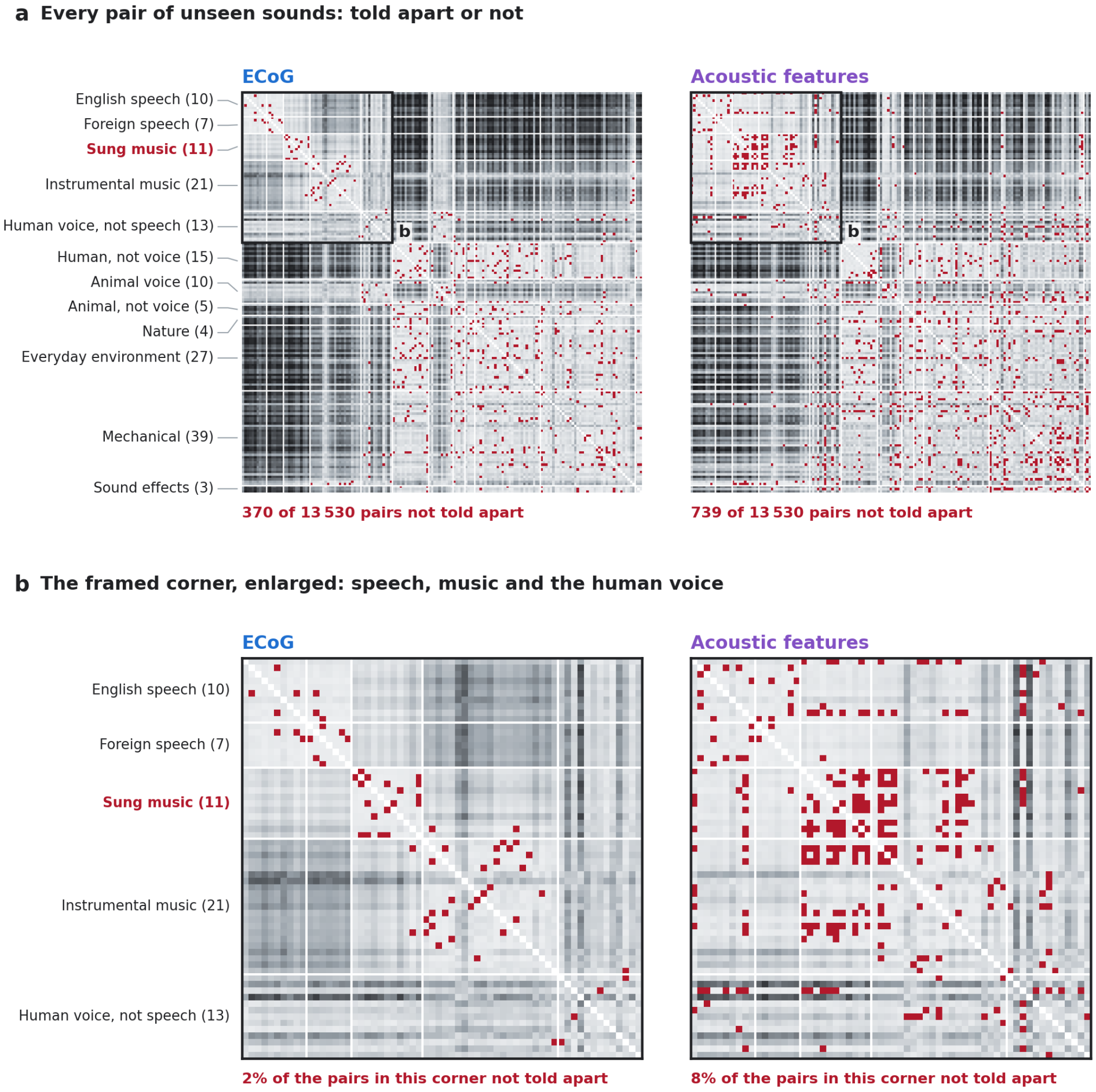

**Fig. 5 | Two unseen sounds.** **a**, Every pair of sounds, sorted by category, with the ECoG description (left) and with acoustic features (right). Grey, the pair was told apart, darker by a wider margin. Red, it was not told apart. Squares on the diagonal are pairs from one category. **b**, The framed corner of **a** enlarged: the 62 sounds of the first five categories. In this corner two sung clips were not told apart in 16% of pairs with ECoG and in 36% with acoustic features, and a sung clip and an instrumental one in 1% and 19%. ECoG is ahead of the acoustic features by 6.0 points in the corner and by 2.2 points in all other pairs.

## ECoG predicts the response over most of auditory cortex

The same predictions can be scored voxel by voxel. For each voxel we correlated, over the unseen sounds, the response predicted from a description with the response measured in the held-out session. The mean correlation over all voxels was 0.156 with the ECoG description, 0.121 with acoustic features and 0.118 with category labels, and ECoG was the better of the first two in 68% of the voxels (Fig. 6). We give these numbers as a description, without intervals.

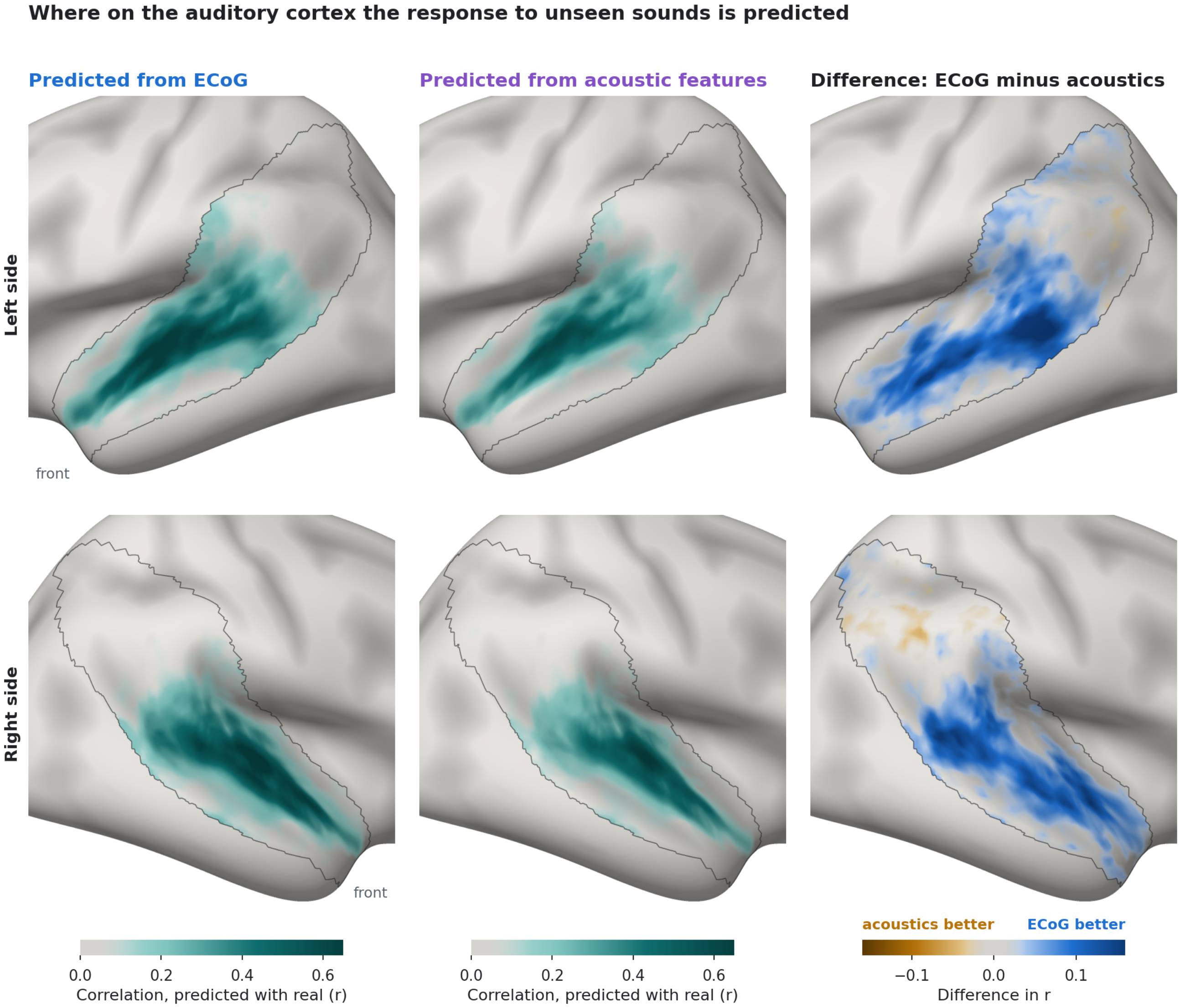

**Fig. 6 | Where ECoG predicts the response to unseen sounds.** Correlation, over unseen sounds, between the response predicted from a description and the response measured in a held-out scan session, averaged over the 10 volunteers and 20 divisions of the sounds, on an inflated template brain (side view of the temporal lobe; top, left hemisphere; bottom, right). Left, predicted from the ECoG description. Middle, predicted from acoustic features. Right, the difference between the two. The thin line encloses the part of the cortex that was scanned. Grey, the bare surface, where the correlation is below 0.05 (difference below 0.01) or nothing was scanned.

## Discussion

### An intracranial prior for non-invasive data

A description of 165 natural sounds measured with electrodes in 15 patients helped to read the same sounds from the fMRI of 10 other people. It did so on sounds that were not used in fitting and in a scan session that was not used either. Three results support this. The two data sets arranged the sounds alike. A regression from fMRI that was asked to follow the ECoG arrangement placed unseen sounds in their groups more often than fMRI alone. And fMRI patterns predicted from the ECoG description told two unseen sounds apart more often than patterns predicted from acoustic features or from category labels.

The word prior needs care. We did not place a probability distribution on anything. The ECoG arrangement entered as the target of a regression, and the regression was the only thing learned from fMRI. In this form the prior tells the regression which directions in the fMRI data are worth reading. fMRI alone has no such guide: its own two main directions separated the groups in 53% of cases, and the two directions chosen to follow ECoG in 80%.

### What the advantage rests on

Much of the advantage is in the description itself. The 15 ECoG components separated the five groups far better than the acoustic features, before fMRI entered. When the two descriptions were matched on this, fMRI followed ECoG more closely for sung music and for speech, and not clearly for the other groups. Five of the 15 components follow speech or sung music, and these are the kinds of sound for which acoustic features lose most when they pass through fMRI: with the acoustic description, half of the unseen sung clips were called speech or instrumental music. The components helped most, then, for sounds with a speaking or a singing voice. This is a statement about ECoG against acoustic features. For these sounds the full voxel pattern of fMRI alone did as well as the ECoG prior (77% and 79%). The pairs test gives the same picture. The advantage of ECoG was largest among speech, music and the human voice, and it rested on sung music.

Norman-Haignere and colleagues reported that selectivity for song is weak in fMRI voxels[4]. Our results are compatible with this and add one point. A regression that is told what to look for can recover the position of unseen sung clips from the fMRI of other people, and it does so better with the ECoG description than with an acoustic one of equal strength. In an earlier step of this work we used the sung-music component alone as a template for detecting song selectivity in fMRI. It detected it no better than category labels ($z = 3.50$ against 3.66), and neither showed a response to sung music beyond the sum of the responses to speech and to music. The present results concern the whole description and not that single component.

The reliability of the components matters. With the 10 components that the original authors regard as reliable, the advantage in naming never-met categories was unchanged, and the advantage for two unseen sounds disappeared. No single component carried either result. We have not tested whether any 10 of the 15 components would do as well as these 10, so we cannot say whether the pairs result needs the five less reliable components or only enough components.

### Limits

The ECoG components were fitted by their authors on the responses to all 165 sounds, the unseen ones included. This uses no fMRI and no labels, and it is how a description of the stimulus is normally used. It does mean that the ECoG description of an unseen sound was available, as an acoustic description would be. The public ECoG files contain the fitted components and no repeated presentations, so we could not refit them on part of the sounds or estimate their noise.

The acoustic control is the set of 69 features released with the ECoG data and subsets of it. A richer acoustic description, such as the layers of a network trained on sound[13], may close part of the gap, and we did not test one. Sung music has 11 clips and speech 17, and the intervals are accordingly wide. The corner of Fig. 5 was marked after seeing the data, and it is the second such split that we examined; pairs with at least one human voice showed no larger advantage than pairs without. The scores of the ECoG prior over the five groups use group centres from the fitted positions of the learning sounds, and those of Fig. 4 use positions predicted without each sound (Methods). The second is the fairer rule for descriptions that fMRI follows weakly, and the two sets of numbers should not be compared directly.

In 10 volunteers and with public data only, an ECoG description from 15 patients arranged unseen sounds in fMRI better than fMRI alone and better than the acoustic features we tried, most clearly for sung music and speech. This suggests that recordings from a few patients can guide the reading of non-invasive data from many.

## Methods

### Data

All data are public and were released by the original authors[1,4]. No data were collected for this study.

The ECoG data[4] contain the response time courses of 15 components to 165 natural sounds (75 samples at 25 per second, from sound onset) and the weight of each component on each of 272 electrodes in 15 patients. The components were obtained by the original authors from broadband gamma power (70–140 Hz) without category labels and without fMRI. The files also give the category of each sound (12 categories) and 69 acoustic features. The released files contain no single-electrode responses to all sounds and no repeated presentations.

The fMRI data[1] contain the response of each voxel to each of the same 165 sounds in each scan session, for 10 volunteers, on a 3 mm grid over the auditory cortex of both hemispheres. Eight volunteers had three sessions and two had two. We kept the grid positions that had a value for every sound in every session of that volunteer, 49,462 voxels over the 10 volunteers. The sounds were matched between the two data sets by name.

### Descriptions of a sound

The ECoG description is the mean of each component over the two seconds of the sound, 15 numbers. The acoustic description is the 69 released features: the energy in six frequency bands (200 to 6,400 Hz) and in $7 \times 9$ bands of spectral and temporal modulation[12], the latter as logarithms. The label description is one indicator per category. For the two-dimensional ECoG map we rebuilt the response of the 272 electrodes to each sound as components times weights, took one minus the Pearson correlation between the electrode patterns of every pair of sounds, and applied classical multidimensional scaling[15]. For the five groups we merged the 12 categories: sung music; English and foreign speech; instrumental music; human and animal voices that are not speech; and all remaining categories.

### Held-out scoring

Every test separates the sounds used for learning from the sounds used for scoring, and it also holds out a scan session. For each session in turn, the learning data are the mean over the other sessions of every volunteer who has that session, with the voxels of the volunteers placed side by side, and the scoring data are the held-out session. Results are averaged over the held-out sessions.

Divisions of the sounds are random, with every category spread over the parts.

### Arrangement of the sounds

The fMRI differences between sounds were one minus the Pearson correlation between their voxel patterns, averaged over sessions, with each voxel centred. The ECoG differences were computed in the same way across electrodes. The two sets were compared with the Spearman correlation over the 13,530 pairs and tested by permuting the sounds of one set 2,000 times. The agreement within fMRI was computed between random halves of the volunteers. Each two-dimensional map is the classical multidimensional scaling of one set of differences. The fMRI map was scaled to the size of the ECoG map and turned by the orthogonal transformation that best aligns the two.

### Regression from fMRI to a description

Equation (1) is a ridge regression[14], and we solved it in its kernel form. Let $\mathbf{X}$ be the matrix of the fMRI patterns of the learning sounds, one row for each sound, with each voxel centred on the learning sounds. Let $\mathbf{E}$ be the matrix of their descriptions, with each column standardized on the learning sounds, and $\mathbf{K} = \mathbf{X}\mathbf{X}^{\mathrm{T}}$. The fitted directions are the columns of $\mathbf{W} = \mathbf{X}^{\mathrm{T}}(\mathbf{K} + \lambda\mathbf{I})^{-1}\mathbf{E}$, and the weights of equation (2) are $\mathbf{a}(u) = (\mathbf{K} + \lambda_j\mathbf{I})^{-1}\mathbf{X}\mathbf{x}_u$. The pattern $\mathbf{x}_u$ of an unseen sound was taken from the held-out session and centred with the voxel means of the learning sounds.

The ridge strength $\lambda_j$ was chosen for each column of $\mathbf{E}$, among five values from $10^{-2}$ to $10^{2}$ times the mean eigenvalue of $\mathbf{K}$, to minimize the leave-one-sound-out error on the learning sounds. This error has a closed form. With $\mathbf{H} = \mathbf{K}(\mathbf{K} + \lambda\mathbf{I})^{-1}$, the placement of a learning sound by a regression that left it out is $\hat{e}_{sj}^{(-s)} = e_{sj} - (e_{sj} - \hat{e}_{sj})/(1 - H_{ss})$.

### Grouping unseen sounds

The sounds were divided into two halves 30 times and each half served once for scoring. An unseen sound was given the group whose centre was nearest, the centre being the mean position of the learning sounds of that group. The score is the share of unseen sounds given their own group, averaged over the five groups so that each counts equally. For a description by itself, positions are the standardized description. For fMRI with a description as target, the positions of the unseen sounds are the outputs of the regression. For the scores of the ECoG prior over the five groups, the centres $\mathbf{c}_g$ of equation (3) are the means of the fitted positions of the learning sounds. In Fig. 4 they are the means of the positions $\hat{e}_{sj}^{(-s)}$ from the regression with that sound left out, so that the centres and the unseen sounds are shrunk alike. For fMRI alone we used the projections on the two leading principal components of the learning patterns, scored in the same way, and the correlation between the voxel pattern of an unseen sound and the mean pattern of each group.

The picture of Fig. 3 was made with five folds of the sounds, repeated 12 times and averaged, so that every sound is placed once from a regression that did not use it.

### Acoustic controls and matched sets

For each division, the 15 acoustic features of the chosen set were selected one at a time on the learning sounds, each time adding the feature that most raised the leave-one-out score of the nearest-centre rule. fMRI was not used. A component was said to follow a group of sounds when its mean response, standardized over the sounds, was highest for that group and the area under the ROC curve for that group against all other sounds exceeded 0.9. For the comparison at equal start in each group (Fig. 4) we scored all 9,948 sets of one to six ECoG components and took, for each group, the sets whose score by themselves on the clips of that group was within 3 points of that of the chosen acoustic features.

### Two unseen sounds

On half of the sounds we fitted a ridge regression from a description to the voxel patterns, with one ridge strength for all voxels chosen by leave-one-sound-out. Predicted and measured patterns of the unseen sounds were centred across voxels and scaled to unit length. A pair of unseen sounds counted as told apart when the sum of the two correlations between each prediction and its own measured pattern exceeded the sum for the swapped assignment. We used 100 divisions and averaged the margin of every pair over divisions and held-out sessions. As a control the ECoG description was attached to the wrong sounds.

### Categories never met in learning

The 12 categories were divided at random into six for learning and six for testing, 200 times. The regression from a description to the voxel patterns was fitted on the sounds of the learning categories. The predicted pattern of an unseen category was the mean predicted pattern of its sounds, leaving out the sound being named. Each unseen sound was given the category, among the six unseen ones, whose predicted pattern correlated best with its measured pattern. Category labels carry nothing in this test, because no learning sound has the label of an unseen category.

### Prediction per voxel

For the first 20 divisions of the two-sounds test we computed, for every voxel, the Pearson correlation over the unseen sounds between the predicted and the measured response, and averaged it over the two halves, the divisions and the held-out sessions. For display the values were averaged over volunteers on the grid and painted on the inflated surface of the FreeSurfer template brain[16].

### Statistics

Intervals are 95% percentile intervals from resampling sounds with replacement within category, or within group for the grouping tests, 2,000 to 5,000 times. For the comparisons at equal start the matched sets were chosen again in every resample. Differences between two descriptions were resampled jointly. The permutation test of the arrangement used 2,000 permutations of the sounds, with a plus-one correction. No correction was made for the number of comparisons reported.

## Data availability

The ECoG components, electrode weights, acoustic features and sound categories are available from the original authors at https://github.com/snormanhaignere/song-ecog-current-biology. The fMRI responses are available at https://github.com/snormanhaignere/natsound165-neuron2015, which links to the voxel responses on the 3 mm grid.

## Code availability

The analysis code is available from the corresponding author upon reasonable request.